\documentclass[aps,prb,longbibliography,groupedaddress,twocolumn,10pt]{revtex4-2}
\usepackage{graphicx}
\usepackage{mathtools}
\usepackage{amsmath}
\usepackage{amssymb}
\usepackage{bbm}
\usepackage{bm}
\usepackage{cancel}
\usepackage{xspace}
\usepackage{braket}
\usepackage{xcolor}
\usepackage{siunitx}
\usepackage{mathrsfs}
\usepackage{comment}
\usepackage{placeins}

\usepackage[export]{adjustbox}
\usepackage{wrapfig}
\usepackage{bbold}
\usepackage{booktabs}

\usepackage{algpseudocode}

\usepackage[colorlinks=true]{hyperref}

\newcommand{\ee}{\mathrm{e}}
\DeclareMathOperator*{\ii}{i}
\newcommand*\dd{\mathop{}\!\mathrm{d}}

\renewcommand{\vec}[1]{\bm{#1}}
\newcommand{\mat}[1]{\bm{#1}}
\newcommand{\kel}[1]{\underline{#1}}

\newcommand{\bratio}{Boltzmann ratio\xspace}
\newcommand{\Brat}{\mathcal{B}}
\newcommand{\Teff}{T_{\mathrm{eff}}}
\newcommand{\kk}{\vec{k}}

\newcommand{\Dphys}{\kel{\Delta}_{\mathrm{ph}}}
\newcommand{\Daux}{\kel{\Delta}_{\mathrm{aux}}}
\newcommand{\beq}{\begin{equation}}
\newcommand{\eeq}{\end{equation}}

\begin{document}

\title{Steady state of bias-driven correlated altermagnets}

\author{Sebastian Alois Fuchs}
\email[]{s.fuchs@tugraz.at}
\author{Enrico Arrigoni}
\email[]{arrigoni@tugraz.at}
\author{Tommaso Maria Mazzocchi}
\email[]{mazzocchi@tugraz.at}
\affiliation{Institute of Theoretical and Computational Physics, Graz University of Technology, 8010 Graz, Austria}

\date{\today}

\begin{abstract}
Altermagnets combine a vanishing net magnetization with a
momentum-dependent, nonrelativistic spin splitting of their band structure.
We study a correlated altermagnet out of equilibrium within  dynamical
mean-field theory, using a two-dimensional Hubbard model in which a
sublattice-dependent next-nearest-neighbor hopping generates a $d$-wave spin
splitting from the local interaction alone. Correlations reduce the magnetic gap
 while enhancing the altermagnetic splitting
beyond the static mean-field value at the same order parameter. Under a bias
voltage applied perpendicular to the plane, the resulting spin-split bands
reduce the transport gap, so that the steady-state current exceeds that of the corresponding antiferromagnet.
 As the system heats up under bias, the spin
splitting decreases more slowly than the order parameter from which it derives, until the heating
destroys the magnetic order in a first-order transition of the
dielectric-breakdown type, which is accompanied by a hysteresis loop.
Above this transition, the current of the altermagnet approaches that of the
antiferromagnet.
\end{abstract}

\maketitle

\section{Introduction}\label{sec:intro}

Recent works have suggested that the textbook classification of collinear magnetic order into ferromagnets and antiferromagnets might be incomplete~\cite{sm.si.22.bc,sm.si.22,mazi.22.an,ha.ya.19,ha.ya.20}. A large family of
compensated collinear magnets exists in which the two opposite-spin sublattices
are related neither by a crystal translation nor by inversion, but by a proper rotation
or a mirror of the crystal. In this case, neither
the combination of time reversal with inversion, $\mathcal{TP}$, nor that
with a crystal translation, $\mathcal{T}\vec{\tau}$, is a symmetry, so that the Kramers-like protection of the spin
degeneracy is lost and the electronic bands acquire a strong,
momentum-dependent and \emph{nonrelativistic} spin splitting even though the net
magnetization vanishes exactly {\cite{sm.si.22.bc,sm.si.22,mazi.22.an}}. \v{S}mejkal \emph{et al.}\ named this third
class \emph{altermagnetism}~\cite{sm.si.22.bc}; in altermagnetic systems, the splitting transforms as a nontrivial even-angular-momentum harmonic ($d$, $g$, or $i$ wave), so that it changes sign between lobes of the Brillouin zone (BZ) and vanishes on a set of nodal planes.
Altermagnets are promising candidates for spintronics~\cite{go.sm.21,sm.he.22,ba.zh.23,sm.ma.22}, because they combine the advantages of antiferromagnets, namely the absence of stray fields and fast terahertz dynamics, with the spin-polarized currents characteristic of ferromagnets.
 Current-driven N\'eel-vector control, already demonstrated in antiferromagnets such as CuMnAs~\cite{wa.ho.16,ju.ma.16,ba.ma.18}, is one such application that extends
to a compensated magnet. The spin splitting has by now been observed directly by angle-resolved photoemission spectroscopy techniques in MnTe and related compounds~\cite{kr.sm.24,le.le.24,os.so.24}.

Most theoretical studies so far treat altermagnets at the level of single-particle
band theory or of mean-field theory.
Some works suggest
 that altermagnetic order can also
be induced by the electron-electron interaction
itself.
A Hubbard-type
model on a lattice whose two magnetic sublattices are connected by a rotation
rather than a translation develops, upon N\'eel ordering, a $d$-wave spin
splitting whose magnitude is the product of the order parameter and the hopping
anisotropy~\cite{da.le.24,gi.me.25,delr.25,du.ho.25,ka.fr.25,br.br.23,fe.va.24,bl.me.26,do.li.25u,ca.fr.26u}.
Since the splitting is proportional to the order parameter, it is intrinsically a
correlation effect, and its magnitude, its temperature dependence and the
associated lifetime broadening require a method that treats local electronic
correlations nonperturbatively. Dynamical mean-field theory (DMFT)~\cite{me.vo.89,ge.ko.92,ge.ko.96} is such a method, and it is the framework we use here.
Its equilibrium version has already been applied to correlated altermagnets~\cite{delr.25,gi.me.25}. Other studies beyond mean-field theory include quantum Monte Carlo simulations of the
correlation-driven altermagnetic anomalous Hall effect~\cite{sa.ha.24}, a
$t/U$ expansion in the strong-coupling regime~\cite{hegd.26u}, and work on altermagnetic polarons~\cite{da.wo.25u}.

The applications envisaged for altermagnets rely on driving an electric current through them, i.e., on their properties out of equilibrium.
In a correlated altermagnet this raises a specific question: since the spin splitting is tied to the magnetic order parameter, its fate under driving depends on how the magnetic order and the Mott/N\'eel gap respond to the current and to the heating that accompanies it.
In a bias-driven correlated insulator, the bias creates charge carriers across the gap, heats up the electronic system, and can destroy
the very order responsible for the spin splitting~\cite{ec.ok.10,ar.we.13,li.ar.15,mu.we.18,ha.ar.23,di.ha.23,le.pr.12}. As a matter of fact, a collapse of magnetic order under an electric current has been reported in correlated Mott insulators such as Ca$_2$RuO$_4$ and Sr$_2$IrO$_4$~\cite{je.wi.20,ca.te.18}.
 A description of quantum transport in altermagnetic systems therefore has to go beyond linear response.
 Nonequilibrium extensions of DMFT~\cite{ao.ts.14} formulated directly in the steady state~\cite{ar.kn.13,ti.do.15,so.do.18,ma.ga.22,ga.we.24} are ideally suited for this
purpose, since they avoid the time propagation altogether and give direct access
to the stationary current, spectral and distribution functions. So far,
nonequilibrium studies of altermagnets have concentrated on optical driving~\cite{si.ra.25u,ji.je.25,es.fa.25u}, while the dc-biased, dissipative steady state of a
correlated altermagnet has to the best of our knowledge not been addressed.

The bottleneck of (nonequilibrium) DMFT is the solution of the impurity problem, and here the accuracy of the solver matters qualitatively and not only
quantitatively. Whether a field-induced collapse of magnetic order is an
intrinsic nonequilibrium effect or simply Joule heating is still disputed~\cite{me.gr.18,ch.hu.19,ma.yo.20,zi.ai.13,ka.ca.20}.
The
auxiliary master equation approach (AMEA)~\cite{ar.kn.13,do.nu.14,do.ga.15,do.so.17,we.lo.23} maps the impurity problem onto
a small auxiliary open quantum system whose hybridization function is fitted to
the physical one. At low temperature and weak coupling to reservoirs, the residual fit error acts as an
artificial heating which accumulates in the DMFT loop~\cite{fu.ar.26u}.
This artifact is largely removed by the
{\em fit-error corrected} AMEA (FEC-AMEA)~\cite{fu.ar.26u}, in which the effect of the fit error is estimated with the nonequilibrium Kajueter-Kotliar iterated perturbation theory (KK-IPT)~\cite{ka.ko.96,ma.ar.26} and used to correct the AMEA result.
FEC-AMEA thus retains the accurate, nonperturbative description of the Hubbard bands provided by AMEA while avoiding the artificial heating.

In this paper,
we use steady-state DMFT with the FEC-AMEA impurity solver to characterize the altermagnetic properties of a two-dimensional (2D) Hubbard model both in equilibrium and under a bias voltage applied perpendicular to the plane. We resolve the $d$-wave spin splitting of the interacting system over the BZ, compute
the current-voltage characteristics of the altermagnet, compare them with those of the corresponding antiferromagnet, and follow the order parameter, the effective temperature, and the spin splitting through the bias-induced breakdown of the magnetic order.

The paper is organized as follows.  Section~\ref{sec:model} introduces the model,
the nonequilibrium setup, and the method, including a summary of the impurity
solver in Sec.~\ref{sec:method}. Our results are presented in
Sec.~\ref{sec:results}: the equilibrium altermagnetic solution in
Sec.~\ref{sec:am}, and the current--voltage characteristics together with the
bias-induced breakdown of the magnetic order in Sec.~\ref{sec:iv}. We conclude
in Sec.~\ref{sec:concl}. Appendix~\ref{sec:am:valid} contains a Hartree-Fock
benchmark of the model~\cite{da.le.24}.
\section{Model and method}\label{sec:model}

\subsection{Hamiltonian}\label{sec:model:H}

\begin{figure}[t]
  \centering
  \includegraphics[width=\linewidth]{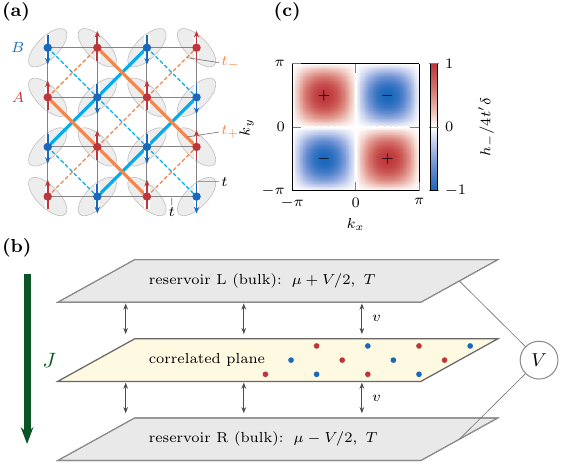}
  \caption{\label{fig:model}{Model and nonequilibrium setup.
  \textbf{(a)} Lattice.  The arrows indicate the staggered magnetic moments
  on sublattice $A$ (red) and $B$ (blue).  The sites are connected by the NN
  hopping $t$ (gray lines) and by the NNN hoppings $t_{+}$ (thick solid
  lines) and $t_{-}$ (thin dashed lines) of Eqs.~\eqref{eq:tprime} and
  \eqref{eq:tpm}, drawn in orange for $A$--$A$ and in light blue for $B$--$B$
  bonds: the strong bond $t_{+}$ runs along $\vec\delta_{2} = \hat x - \hat y$
  on $A$ and along $\vec\delta_{1} = \hat x + \hat y$ on $B$.  The shaded
  ellipses sketch an anisotropic local environment, rotated by $90^{\circ}$
  between the two sublattices, that would produce such hoppings.
  \textbf{(b)} Setup.  Each site of the correlated plane is coupled with
  strength $v$ to two reservoirs, L and R, at chemical potentials
  $\mu \pm V/2$ and temperature $T$
  [Eqs.~\eqref{eq:gammaR}--\eqref{eq:gammaK}].  The bias voltage $V$ drives a
  charge current $J$ perpendicular to the plane.
  \textbf{(c)} Form factor $h_{-}(\kk)$ of Eq.~\eqref{eq:hpm} in the
  Brillouin zone, in units of $4t'\delta$.  It has $d_{xy}$ symmetry, with
  nodal lines $k_{x} = 0$ and $k_{y} = 0$ (dashed) separating four lobes of
  alternating sign.}}
\end{figure}

We consider the single-band Hubbard model on a two-dimensional square lattice
with a bipartite $A/B$ decomposition, sketched in Fig.~\ref{fig:model}(a),
\begin{align}
  \hat H &= -t \sum_{\langle ij\rangle \sigma} \hat c^{\dagger}_{i\sigma} \hat c^{\phantom{\dagger}}_{j\sigma}
            - \sum_{\langle\langle ij\rangle\rangle \sigma} t'_{ij}\,
              \hat c^{\dagger}_{i\sigma} \hat c^{\phantom{\dagger}}_{j\sigma} \nonumber\\
         &\quad + U \sum_{i} \hat n_{i\uparrow} \hat n_{i\downarrow}
            + \varepsilon_{f} \sum_{i\sigma} \hat n_{i\sigma} ,
  \label{eq:H}
\end{align}
where $\langle ij \rangle$ and $\langle\langle ij \rangle\rangle$ denote
nearest-neighbor (NN) and next-nearest-neighbor (NNN) bonds, respectively, $U$
is the local Hubbard interaction, and $\varepsilon_{f}$ is the on-site energy.  The NN
hopping $t$ sets the unit of energy, and we set $\hbar = k_{B} = e = 1$.
Sites with an even $i_{x}+i_{y}$ belong to sublattice $A$, the others to $B$, so that the NN bonds connect the two sublattices while the NNN bonds along the diagonals $\vec\delta_{1} = \hat x + \hat y$ and $\vec\delta_{2} = \hat x - \hat y$ connect sites of the same sublattice and, thus, break particle-hole symmetry.

Altermagnetism is encoded in the NNN hopping alone: we make the two
diagonals inequivalent and \emph{interchange} them between the two sublattices,
\begin{equation}
  t'_{ij} =
  \begin{cases}
    t_{-},\ t_{+} & i \in A,\ \ j = i + \vec\delta_{1},\ i + \vec\delta_{2}\\[2pt]
    t_{+},\ t_{-} & i \in B,\ \ j = i + \vec\delta_{1},\ i + \vec\delta_{2}
  \end{cases}
  \label{eq:tprime}
\end{equation}
with
\begin{equation}
  t_{\pm} = t'(1 \pm \delta), \qquad r \equiv t'/t .
  \label{eq:tpm}
\end{equation}
Throughout this work we keep the anisotropy fixed at $\delta = 0.2$ and use $r$
as the control parameter; $r = 0$ recovers the plain bipartite
antiferromagnet.  This is the minimal lattice realization of altermagnetism
discussed in Refs.~\cite{da.le.24,br.br.23,delr.25}; the two sublattices are
mapped onto each other by a $C_{4}$ rotation combined with a translation, but
not by a translation or an inversion alone, which is precisely the
altermagnetic condition \cite{sm.si.22.bc}.

Since the NNN hoppings of Eq.~\eqref{eq:tprime} differ on the two sublattices, the unit cell contains two sites, one of each sublattice.
 Accordingly, we introduce the Bloch operators
\begin{equation}
  \hat c_{\kk\lambda\sigma} = \sqrt{\frac{2}{N}} \sum_{i\in\lambda}
     \ee^{-\ii\,\kk\cdot\vec R_{i}}\, \hat c_{i\sigma} ,
  \qquad \lambda = A,B,
  \label{eq:bloch}
\end{equation}
where $N$ is the number of lattice sites, $\vec R_{i}$ is the position of site $i$, and $\kk$ runs over the reduced BZ of the two-site unit cell.
In terms of the vector
(see also Sec.~\ref{sec:model:dmft})
$\hat{\vec c}_{\kk\sigma} \equiv (\hat c_{\kk A \sigma}, \hat c_{\kk B \sigma})^{T}$, the
noninteracting part of Eq.~\eqref{eq:H} reads $\hat H_{0} = \sum_{\kk\sigma}
\hat{\vec c}^{\dagger}_{\kk\sigma} \mat{H}(\kk) \hat{\vec c}^{\phantom{\dagger}}_{\kk\sigma}$
with\footnote{The $\kk$-sum here, and wherever a $\kk$-sum appears below (e.g.\ the
local Green's function of Sec.~\ref{sec:model:dmft}), formally runs over the
reduced BZ of the two-site unit cell. In practice we evaluate it on a
uniform $N_{\kk}=180\times180$ grid covering the full $(-\pi,\pi]^{2}$
square BZ instead, which gives exactly the same result: $h_{A}(\kk)$,
$h_{B}(\kk)$, and $|\gamma(\kk)|^{2}$ all have the periodicity of the
reduced BZ, so every point of the full grid has a partner with an identical
triple of values, and the normalized sum over the doubled grid is identical
to the sum over the reduced BZ with half as many points.}
\begin{equation}
  \mat{H}(\kk) =
  \begin{pmatrix} h_{A}(\kk) & \gamma(\kk) \\ \gamma^{*}(\kk) & h_{B}(\kk) \end{pmatrix},
  \label{eq:Hk}
\end{equation}
\begin{align}
  \gamma(\kk)   &= -2t\,(\cos k_{x} + \cos k_{y}), \label{eq:gammak}\\
  h_{A/B}(\kk)  &= -4t'\big(\cos k_{x}\cos k_{y} \pm \delta \sin k_{x}\sin k_{y}\big).
  \label{eq:hAB}
\end{align}
Since the hopping amplitudes $t$ and $t'$ are spin independent,
$\mat{H}(\kk)$ carries no spin index, and the noninteracting bands are spin
degenerate. The spin splitting derived below therefore originates entirely
from the interaction and not from the bare dispersion.

It is convenient to split the diagonal into a sublattice-symmetric and a
sublattice-staggered part, $h_{\pm}(\kk) = [h_{A}(\kk) \pm h_{B}(\kk)]/2$:
\begin{align}
  \begin{split}
  h_{+}(\kk) & = -4t^{\prime} \cos k_{x} \cos k_{y}, \\
  h_{-}(\kk) & = -4t^{\prime}\delta \, \sin k_{x} \sin k_{y}.
  \label{eq:hpm}
  \end{split}
\end{align}
$h_{+}$ is the usual NNN dispersion, which breaks particle-hole symmetry but
not the spin degeneracy.  Altermagnetism originates from $h_{-}$, which
has $d_{xy}$ symmetry [Fig.~\ref{fig:model}(c)].  Indeed, adding to Eq.~\eqref{eq:Hk} a static staggered exchange field
$\Delta_{m} = U m /2$, where $m = n_{A\uparrow}-n_{A\downarrow} =
-(n_{B\uparrow}-n_{B\downarrow})$ is the staggered magnetization and
$n_{\lambda\sigma}$ the occupation of spin $\sigma$ on sublattice $\lambda$,
and diagonalizing the resulting Hamiltonian gives, with $\sigma = +1$ ($-1$)
for spin up (down),
\begin{equation}
  E_{\sigma \pm}(\kk) = h_{+}(\kk) \pm
  \sqrt{\big[h_{-}(\kk) - \sigma \Delta_{m}\big]^{2} + |\gamma(\kk)|^{2}} ,
  \label{eq:bands}
\end{equation}
so that to leading order in the anisotropy the spin splitting of either band is
\begin{equation}
  \Delta_{s}(\kk) \equiv E_{\uparrow\pm}(\kk) - E_{\downarrow\pm}(\kk)
  \simeq \pm\, \frac{ 4 U m\, t' \delta\, \sin k_{x} \sin k_{y}}
                    {\sqrt{\Delta_{m}^{2} + |\gamma(\kk)|^{2}}} .
  \label{eq:splitting}
\end{equation}
Equation~\eqref{eq:splitting} contains the three defining features of an
altermagnet originating from interactions: the splitting is (i) proportional to the order parameter $m$ and
therefore an interaction effect, (ii) proportional to the hopping anisotropy
$t'\delta$, and (iii) of $d$-wave form, with nodal lines along $k_{x}=0$ and
$k_{y}=0$ and four alternating lobes, so that $\sum_{\kk}\Delta_{s}(\kk) = 0$
and the net magnetization vanishes.

\subsection{Two-terminal setup and bias voltage}\label{sec:model:noneq}

To address charge transport across a correlated altermagnet in a simple
setting, we couple each site of the layer to two fermionic reservoirs, left
(L) and right (R), with different chemical potentials
[Fig.~\ref{fig:model}(b)].
The hybridization strength with each reservoir is $v$.
A Hubbard layer coupled directly to nonmagnetic metallic reservoirs would
lose its magnetic order already for small $v$, since the reservoirs provide states at the Fermi
level, which fill the gap.
To avoid this, in the DMFT spirit we adjust the reservoirs so that the local retarded Green's function at
the contact is equal to that of the layer,
$G^{R}_{\mathrm{loc},\lambda\sigma}(\omega)$ (see Sec.~\ref{sec:model:dmft}),
including its dependence on spin $\sigma$ and sublattice $\lambda$. This quantity is
determined self-consistently within the DMFT loop.
The reservoirs then contribute a local term $\kel{\gamma}_{\lambda\sigma}(\omega)$
to the self-energy~\footnote{Here the underline denotes the Keldysh matrix structure
introduced in Sec.~\ref{sec:model:dmft}.}. Its retarded component is
\begin{equation}
  \gamma^{R}_{\lambda\sigma}(\omega) = 2v^{2}\, G^{R}_{\mathrm{loc},\lambda{\sigma}}(\omega),
  \qquad \lambda = A,B,
  \label{eq:gammaR}
\end{equation}
and its Keldysh component is
\begin{equation}
  \gamma^{K}_{\lambda\sigma}(\omega) = 2\ii \big[1 - 2F_{\gamma}(\omega)\big]\,
      \mathrm{Im}\,\gamma^{R}_{\lambda{\sigma}}(\omega) .
  \label{eq:gammaK}
\end{equation}
Here,
\begin{equation}
  F_{\gamma}(\omega) = \tfrac12 \big[ f_{T}(\omega - \mu_L)
                                    + f_{T}(\omega - \mu_R) \big]
  \label{eq:Fgamma}
\end{equation}
is the distribution function of the reservoirs,
$f_{T}(\omega) = (\ee^{\omega/T}+1)^{-1}$ is the Fermi function at the
temperature $T$, which is the same for both reservoirs, and
$\mu_L=V/2$ and $\mu_R=-V/2$ are the chemical potentials of the left and of
the right reservoir, so that $V$ is the bias voltage.

In the particle-hole symmetric case, $t'=0$, the choice
$\varepsilon_f=-U/2$ yields half filling, $n=1$.
For $t'\neq0$ particle-hole symmetry is broken, and the filling obtained with
$\varepsilon_f=-U/2$ deviates from unity. In the DMFT calculations for
$r = 0.05$ in Sec.~\ref{sec:results}, we therefore shift the chemical
potentials of the reservoirs to $\mu_{L,R} = 0.05\,t \pm V/2$, which yields
$n=1$ within an accuracy of $0.1\,\%$ (see Sec.~\ref{sec:am}). In the Hartree-Fock benchmark of
Appendix~\ref{sec:am:valid}, where $t'$ is larger, $\varepsilon_f$ is
similarly adjusted to fix $n=1$.

Unless stated otherwise, we use $v = 0.5{\,t}$ and $T = 0.02\,t$. This transport geometry
has been used previously
for correlated heterostructures and Mott photovoltaic devices~\cite{ti.do.15,ti.do.16,so.do.18,ga.we.24}, and it has the practical advantage
that the bias does not break the translational symmetry within the plane, so
that the DMFT self-consistency requires only one single-site impurity problem per sublattice.

 The particle
current flowing from reservoir $\alpha$ into a site of sublattice $\lambda$ in
spin channel $\sigma$ follows from the Meir--Wingreen formula
\cite{me.wi.92,ja.wi.94},
\begin{equation}
  I_{\alpha\lambda\sigma} = -\int\!\frac{\dd\omega}{2\pi}\,
      \mathrm{Re}\Big[ \gamma^{K}_{\alpha\lambda{\sigma}} G^{A}_{\mathrm{loc},\lambda\sigma}
      + \gamma^{R}_{\alpha\lambda{\sigma}} G^{K}_{\mathrm{loc},\lambda\sigma} \Big] .
  \label{eq:MW}
\end{equation}
Here, $\kel{\gamma}_{\alpha\lambda\sigma}$ is the contribution of reservoir
$\alpha = \mathrm{L},\mathrm{R}$ to $\kel{\gamma}_{\lambda\sigma}$, i.e.,
$\gamma^{R}_{\alpha\lambda\sigma} = \gamma^{R}_{\lambda\sigma}/2$ and
$\gamma^{K}_{\alpha\lambda\sigma} = \ii\,[1 - 2 f_{\alpha}(\omega)]\,
\mathrm{Im}\,\gamma^{R}_{\lambda\sigma}$ with
$f_{\alpha}(\omega) = f_{T}(\omega - \mu_{\alpha})$.
The total \emph{charge} current $J$ \emph{per site} is obtained by averaging over the two sublattices and symmetrizing with respect to the two reservoirs,
\begin{eqnarray}
  J &=&  \frac{1}{4}\sum_{\lambda\sigma} J_{\lambda\sigma} \nonumber \\
 J_{\lambda\sigma}&=&
      \big( I_{\mathrm{L}\lambda\sigma} - I_{\mathrm{R}\lambda\sigma} \big) .
  \label{eq:Jdef}
\end{eqnarray}
Because both reservoirs share the same retarded hybridization, the coupling is
proportionate and the $G^{K}$ term of Eq.~\eqref{eq:MW} cancels identically in
the difference \eqref{eq:Jdef}.  What remains is a Landauer-like expression in
which the \emph{interacting} local spectral function appears,
\begin{equation}
  J = \frac{1}{8}\sum_{\lambda\sigma}\int\!\dd\omega\;
      \Gamma_{\lambda{\sigma}}(\omega)\, A_{\lambda\sigma}(\omega)\,
      \big[ f_{\mathrm{L}}(\omega) - f_{\mathrm{R}}(\omega) \big] ,
  \label{eq:MWred}
\end{equation}
with $\Gamma_{\lambda{\sigma}} = -2\,\mathrm{Im}\,\gamma^{R}_{\lambda{\sigma}}$ and
$A_{\lambda\sigma} = -\mathrm{Im}\,G^{R}_{\mathrm{loc},\lambda\sigma}/\pi$.

The spin current per site is in principle given by
$\frac{1}{4}\sum_{\lambda\sigma} \sigma J_{\lambda\sigma}$.
However, local quantities are invariant under the exchange of the two
sublattices combined with a spin flip, so that $J_{A\sigma} = J_{B\bar\sigma}$,
where $\bar\sigma \equiv -\sigma$. Therefore, the total spin current
perpendicular to the layer vanishes.
To expose the altermagnetic character of the transport, one thus
needs a momentum- or sublattice-resolved decomposition of
Eq.~\eqref{eq:MWred}, which we address in Sec.~\ref{sec:iv}.

\subsection{Steady-state DMFT}\label{sec:model:dmft}

We use the steady-state formulation of nonequilibrium DMFT
\cite{ao.ts.14,ar.kn.13}, in which time-translation invariance is assumed from
the outset, so that all two-point functions depend on a single real frequency
$\omega$. Besides $\omega$, the spin $\sigma$, and, for lattice quantities, the
crystal momentum $\kk$ of the layer, a two-point function $X$ carries two
Keldysh and two sublattice indices. We use two independent $2\times2$ matrix
notations for them. An underline denotes the matrix in Keldysh space,
\begin{equation}
  \kel{X} = \begin{pmatrix} X^{R} & X^{K} \\ 0 & X^{A} \end{pmatrix} ,
  \label{eq:kel}
\end{equation}
which consists of the retarded ($R$), Keldysh ($K$), and advanced ($A$)
components, with $X^{A} = (X^{R})^{\dagger}$. Boldface denotes a $2\times2$
matrix in sublattice space, such as $\mat{H}(\kk)$ in Eq.~\eqref{eq:Hk}, with
elements $X_{\lambda\lambda'}$, where $\lambda,\lambda' = A,B$. The two
notations can be combined: each component of $\kel{\mat{X}}$ in Keldysh space
can be a matrix in sublattice space. Local quantities, i.e., the local Green's
function and the self-energies introduced below, are diagonal in the
sublattice index, and we denote their diagonal elements by a single index,
e.g., $G_{\mathrm{loc},\lambda\sigma} \equiv (\mat{G}_{\mathrm{loc},\sigma})_{\lambda\lambda}$.
Within DMFT, the self-energy $\kel{\Sigma}_{\lambda\sigma}(\omega)$ is local, but
it depends on sublattice and spin.
The lattice Green's function is
\begin{equation}
  \kel{\mat{G}}_{\sigma}(\kk,\omega) = \Big[ \left(\omega - \varepsilon_{f}\right) \mathbb{1} - \mat{H}(\kk)
    - \kel{\mat{\Sigma}}_{\sigma}(\omega) - \kel{\mat{\gamma}}{_{\sigma}}(\omega) \Big]^{-1} ,
  \label{eq:Glatt}
\end{equation}
where the interaction $\mat{\Sigma}_{\sigma}$ and reservoir $\mat{\gamma}_{\sigma}$ self-energies are diagonal in the sublattice index.
The local Green's function $\kel{\mat{G}}_{\mathrm{loc},\sigma}(\omega) = N_{\kk}^{-1}\sum_{\kk}
\kel{\mat{G}}_{\sigma}(\kk,\omega)$, where $N_{\kk}$ is the number
of $\kk$ points, defines, via the Dyson equation, the hybridization function
\begin{equation}
  \kel{\Delta}_{\mathrm{ph},\lambda\sigma}(\omega) = \omega - \varepsilon_{f}
    - \big[\kel{G}_{\mathrm{loc},\lambda\sigma}(\omega)\big]^{-1}
    - \kel{\Sigma}_{\lambda\sigma}(\omega)
  \label{eq:Delta}
\end{equation}
of the two impurity problems, one for each sublattice $\lambda = A,B$. These are solved
as described in Sec.~\ref{sec:method}.  We do not impose explicitly the
$A\!\uparrow\,\leftrightarrow\,B\!\downarrow$ symmetry of the antiferromagnetic
solution but let it emerge, which serves as a consistency check.
A small staggered field $h_{\mathrm{loc}}$ is applied in the first iterations to
seed the magnetic solution and is switched off once the loop has almost
converged.\footnote{We adopt the following notational convention for this and the
remaining sections. A quantity written without an explicit sublattice label
$\lambda$ is understood to be already summed over the two sublattices --
whereas $\lambda$ is kept explicit whenever the two sublattices are
distinguished. Likewise, a spin label $\sigma$
that is dropped indicates a sum over both spin channels; $\sigma$ is kept explicit whenever
the two spins are compared or differenced, which is the case throughout most
of what follows. Unless stated otherwise, all results below use $N_{\kk} =
180\times180$ $\kk$-points.}

\subsection{Impurity solver}\label{sec:method}

The impurity problem defined by the hybridization function of Eq.~\eqref{eq:Delta}, $U$, and $\varepsilon_{f}$ is solved with
FEC-AMEA, introduced
in Ref.~\cite{fu.ar.26u}.
Here, we only sketch the approach and refer to that paper for details.

In AMEA~\cite{ar.kn.13,do.nu.14,do.so.17} the physical hybridization $\Dphys$ is
replaced by the hybridization $\Daux$ of an auxiliary open quantum system, which consists of the impurity and $N_{B}$ bath sites~\footnote{In this paper we use $N_B=6$.}
coupled
to Markovian environments and whose parameters are fitted such that $\Daux$ is as close as possible to $\Dphys$. The many-body Lindblad problem of the auxiliary system is solved by a configuration
interaction expansion \cite{we.lo.23}.  The solver is essentially exact for the auxiliary problem and therefore returns the corresponding self-energy $\Sigma[\Daux]$.
The only error thus originates from the difference between $\Daux$ and $\Dphys$, i.e., from the fit error, which leads to a difference between
$\Sigma[\Daux]$ and the unknown $\Sigma[\Dphys]$.
The fit-error corrected scheme estimates this difference by resorting to the spin-dependent extension of the nonequilibrium KK-IPT~\cite{ma.ar.26,fu.ar.26u}, which is an explicit functional of the hybridization
 and can therefore be evaluated both for $\Daux$ and $\Dphys$, albeit approximately.

 For the imaginary part of the retarded self-energy, the correction reads
\begin{equation}
  \mathrm{Im}\,\Sigma^{R}_{\mathrm{FEC},\lambda\sigma}(\omega)
  = \mathrm{Im}\,\Sigma^{R}_{\mathrm{AMEA},\lambda\sigma}(\omega) \,
    \frac{\mathrm{Im}\,\Sigma^{R}_{\mathrm{IPT},\lambda\sigma}(\omega)}
         {\mathrm{Im}\,\Sigma^{R}_{\mathrm{IPT\text{-}aux},\lambda\sigma}(\omega)} ,
  \label{eq:mixR}
\end{equation}
where $\Sigma_{\mathrm{IPT}}$ and $\Sigma_{\mathrm{IPT\text{-}aux}}$ denote the
KK-IPT solutions obtained with $\Dphys$ and with $\Daux$, respectively; this
form manifestly preserves the sign of $\mathrm{Im}\,\Sigma^{R}$ and hence
causality. The real part is then reconstructed from the Kramers-Kronig
relation together with the exact Hartree shift $Un_{\lambda\bar\sigma}$.

The same multiplicative correction is applied, separately for each spin and
sublattice, to the \bratio $\Brat_{\Sigma} = F_{\Sigma}/(1-F_{\Sigma})$ of the
self-energy distribution function
\begin{equation}
  F_{\Sigma}(\omega) = \frac12\left(1 - \frac{\mathrm{Im}\,\Sigma^{K}(\omega)}
                                         {2\,\mathrm{Im}\,\Sigma^{R}(\omega)}\right) ,
  \label{eq:Fdef}
\end{equation}
rather than to $F_{\Sigma}$ itself, so that the corrected
distribution function stays within $[0,1]$.
The approach becomes exact if either the fit or the KK-IPT self-energy is exact.

In equilibrium $\Brat_{\Sigma}$ reduces to the Boltzmann factor $\ee^{-(\omega-\mu)/T}$, and we define the effective temperature of a solution in and out of equilibrium as
\begin{equation}
  \Teff^{-1} = -\left.\frac{\partial \ln\Brat_{\Sigma}}{\partial\omega}\right|_{\omega=\mu} ,
  \label{eq:Teff}
\end{equation}
where $\mu = (\mu_L+\mu_R)/2$ is the mean chemical potential of the two reservoirs.

\FloatBarrier

\section{Results}\label{sec:results}
\subsection{Equilibrium correlated  altermagnet}\label{sec:am}

\begin{figure}[t]
  \centering
  \includegraphics[width=\linewidth]{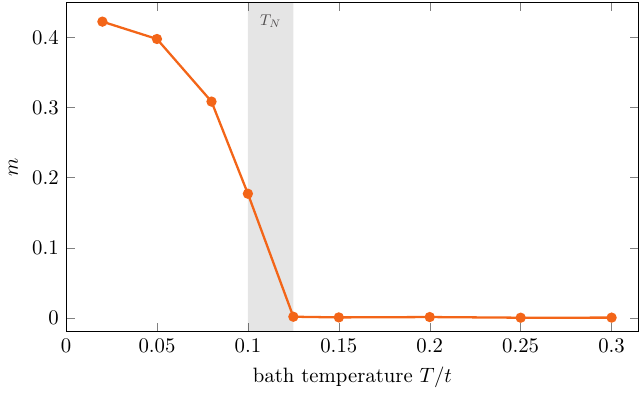}
  \caption{\label{fig:neel}Staggered magnetization $m$ in equilibrium
  ($V = 0$) as a function of the reservoir temperature $T$ for $U = 4\,t$,
  $r = 0.05$, $\delta = 0.2$, and $v = 0.5\,t$.  The shaded area marks the interval
  $0.10\,t < T < 0.125\,t$ that brackets the N\'eel temperature $T_{N}$ of
  the FEC-AMEA solution.
}
\end{figure}

We first consider the equilibrium case, $V=0$, for $U = 4\,t$,
$r = 0.05$, and $\delta = 0.2$, and solve the DMFT equations with the FEC-AMEA
impurity solver sketched in Sec.~\ref{sec:method}.
Since $r\neq0$ breaks particle-hole symmetry, we fix the reservoir
chemical potential to $\mu = 0.05\,t$, which
keeps the filling close to $n=1$ (see below).
For a magnetic solution, in which the spectral weight at the
chemical potential is suppressed, an accurate treatment of the temperature,
as provided by FEC-AMEA, is essential.
This can be seen in Fig.~\ref{fig:neel}, which displays the staggered magnetization
$m$ as a function of the reservoir temperature $T$. The magnetic order sets in
below the N\'eel temperature $T_{N}$, which lies between $0.10\,t$ and
$0.125\,t$. Such low temperatures cannot be reached by plain AMEA, whose
artificial heating destroys the magnetic order~\cite{fu.ar.26u}.

\begin{figure*}[t]
  \centering
  \includegraphics[width=\textwidth]{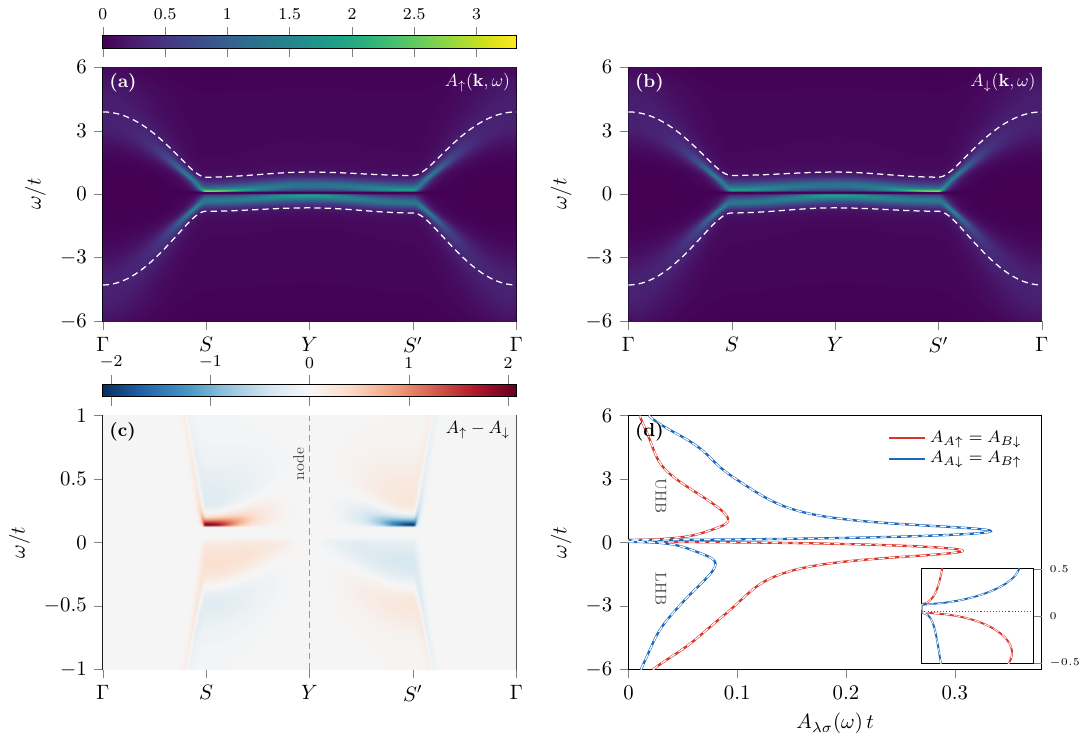}
  \caption{\label{fig:bands}Spectral functions of the correlated
  altermagnet in equilibrium for $T = 0.02\,t$ and remaining parameters as in Fig.~\ref{fig:neel}.
  \textbf{(a)}, \textbf{(b)} Spin-resolved spectral function
$A_{\sigma}(\kk,\omega)$ [Eq.~\eqref{atrace}]
along the path $\Gamma \to S \to Y \to S' \to \Gamma$ with
  $S = (-\pi/2,\pi/2)$, $Y = (0,\pi)$, and $S' = (\pi/2,\pi/2)$ (common color
  scale).  White dashed lines: Hartree bands of Eq.~\eqref{eq:bands}
  evaluated with the same $m$ as the DMFT solution.
  \textbf{(c)} Difference $A_{\uparrow}(\kk,\omega) -
  A_{\downarrow}(\kk,\omega)$ along the same path for $|\omega| \le t$;
  outside this window it stays below $5\,\%$ of its maximum.  The vertical
  dashed line marks the node at $Y$.
  \textbf{(d)} Local spectral functions $A_{\lambda\sigma}(\omega)$
  (horizontal axis).
 Solid lines: sublattice $A$.  White dashed lines on top
  of them: sublattice $B$ with opposite spin, drawn using the symmetry
  $A_{A\sigma} = A_{B\bar\sigma}$. UHB/LHB label the upper/lower Hubbard
  bands. Inset: zoom onto the gap, with the dotted
  line marking the chemical potential $\omega=\mu=0.05\,t$, showing that it
  lies inside the gap but closer to the upper edge of the lower band than
  to the lower edge of the upper band.
}
\end{figure*}

Figures~\ref{fig:bands}(a) and \ref{fig:bands}(b) display the spin- and
momentum-resolved spectral function
\begin{equation}
\label{atrace}
A_{\sigma}(\kk,\omega) = -\frac1\pi \mathrm{Im}\,\mathrm{Tr}\,
  \mat{G}^{R}_{\sigma}(\kk,\omega) ,
\end{equation}
where the trace is taken over the sublattices, for the lowest temperature of
Fig.~\ref{fig:neel}, $T = 0.02\,t$.
Here, the staggered magnetization is $m=0.423$, which corresponds to the
Hartree gap parameter $\Delta_{m} = Um/2 = 0.845\,t$. For comparison, the white
dashed lines [Fig.~\ref{fig:bands}(a),(b)] show the static mean-field bands of Eq.~\eqref{eq:bands}
evaluated with the \emph{same} $m$. Correlations beyond Hartree-Fock not only
considerably broaden the bands near the Fermi level, but also significantly
reduce the gap.
Since particle-hole symmetry is broken for $r\neq0$, the chemical potential,
$\omega=\mu=0.05\,t$, does not lie in the middle of the gap but closer to the
upper edge of the lower band [see the local spectral functions in
Fig.~\ref{fig:bands}(d)], and the filling, $n = 0.999$, is slightly below one.

Figure~\ref{fig:bands}(c) displays the difference between the spectral functions of the two spin directions. As expected from symmetry,
it changes sign between the $S$ and $S'$ lobes and vanishes at the
high-symmetry points $\Gamma$ and $Y$.

\begin{figure}[t]
  \centering
  \includegraphics[width=\linewidth]{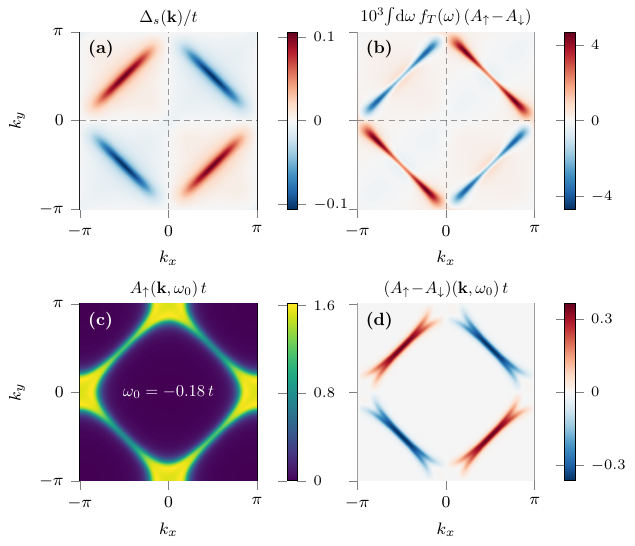}
  \caption{\label{fig:bzsplit}
Momentum-resolved spin splitting in the
  Brillouin zone for the equilibrium solution of Fig.~\ref{fig:bands}.
  \textbf{(a)} Spin splitting of the lower band, $\Delta_{s}(\kk)$
[Eq.~\eqref{deltas}].
 Its largest value is
  $|\Delta_{s}| = 0.105\,t$.
Dashed lines: nodal lines $k_{x} = 0$ and
  $k_{y} = 0$ of Eq.~\eqref{eq:splitting}.
  \textbf{(b)} Spin polarization of the occupied states,
  $\int\!\dd\omega\, f_{T}(\omega)\,[A_{\uparrow}(\kk,\omega) -
  A_{\downarrow}(\kk,\omega)]$, multiplied by $10^{3}$, with $f_{T}$ the
  Fermi function.
  \textbf{(c)} Constant-energy map $A_{\uparrow}(\kk,\omega_{0})$ at
  $\omega_{0} = -0.16\,t$, the frequency below the chemical potential at
  which the two spin channels differ most.
  \textbf{(d)} Difference $A_{\uparrow}(\kk,\omega_{0}) -
  A_{\downarrow}(\kk,\omega_{0})$.}
\end{figure}

The altermagnetic splitting is not reduced by this strong band renormalization but
in fact enhanced.  Figure~\ref{fig:bzsplit}(a) shows
the spin splitting $\Delta_{s}(\kk)$ of the lower band in the
BZ of the square lattice, $|k_{x}|, |k_{y}| \le \pi$, which contains the reduced
BZ of the two-site unit cell twice \cite{note.gauge}. For the DMFT solution we
define it as
[cf.\ Eq.~\eqref{eq:splitting}]
\begin{equation}
\label{deltas}
\Delta_{s}(\kk) \equiv
\omega^{\rm peak}_{\uparrow}(\kk)-\omega^{\rm peak}_{\downarrow}(\kk) \;,
\end{equation}
where $\omega^{\rm peak}_{\sigma}(\kk)$ is the position of the maximum of the spectral function
$A_{\sigma}(\kk,\omega)$ of Eq.~\eqref{atrace}
for $\omega < 0$.
The result shows
the same four-lobe pattern as Eq.~\eqref{eq:splitting},
with nodal lines along $k_{x} = 0$ and $k_{y} = 0$, and is largest at $S =
(-\pi/2,\pi/2)$ and the three equivalent points.
At the point $S$ the
interband term $\gamma(\kk)$ vanishes, so that the mean-field splitting is given
exactly by Eq.~\eqref{eq:splitting}, $|\Delta_{s}| = 8t'\delta = 0.08\,t$.
The DMFT splitting at $S$, $0.105\,t$, is a
third larger than this mean-field value.  The splitting is therefore not simply given by the band-structure
effect evaluated at a renormalized order parameter: while correlations shift
the quasiparticle bands toward the Fermi level with respect to the Hartree
dispersion, more strongly near $Y$ and $S/S'$ and only weakly near $\Gamma$ (cf.\ Fig.~\ref{fig:bands}),
the spin splitting is not reduced accordingly but \emph{enhanced}.

Figure~\ref{fig:bzsplit}(b) shows the spin polarization of the occupied
states. It displays the same four-lobe pattern and is concentrated on the magnetic zone boundary
$|k_{x}|+|k_{y}|=\pi$, where $\gamma(\kk)$ vanishes.  Figures~\ref{fig:bzsplit}(c) and \ref{fig:bzsplit}(d) show a
constant-energy cut at $\omega_{0}=-0.16\,t$, below the chemical
potential. In (c), the spin-up spectral weight is concentrated in
four lobes pointing toward the zone-boundary midpoints $(\pm\pi,0)$,
$(0,\pm\pi)$. The difference between the two spin directions in (d) reproduces the
four-lobe $d_{xy}$ pattern of (a) and (b) at this single energy.

\begin{figure}[t]
  \centering
  \includegraphics[width=\linewidth]{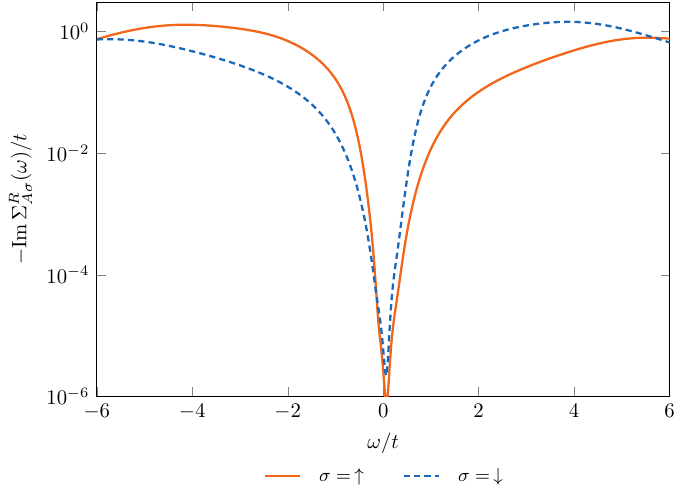}
  \caption{\label{fig:selfenergy}Imaginary part of the retarded
  self-energy on sublattice $A$, $-\mathrm{Im}\,\Sigma^{R}_{A\sigma}(\omega)$,
  for the two spin directions on a logarithmic scale, for the equilibrium
  solution of Figs.~\ref{fig:bands} and \ref{fig:bzsplit}.  By symmetry, the
  two spin directions are interchanged on sublattice $B$.}
\end{figure}

Figure~\ref{fig:selfenergy} shows
the imaginary part of the retarded self-energy, $-\mathrm{Im}\,\Sigma^{R}_{A\sigma}(\omega)$,
for the equilibrium
  solution of Figs.~\ref{fig:bands} and \ref{fig:bzsplit}.
As expected, the two spin directions differ. In both cases the scattering rate is strongly suppressed around the chemical potential,
i.e., in the region of the gap,
 and rises sharply
once the Hubbard bands are reached at $\omega \approx 2\,t$, peaking somewhat higher for spin down
than for spin up.

\FloatBarrier

\subsection{Current--voltage characteristics}\label{sec:iv}

We now
turn to the nonequilibrium case, in which a bias voltage is applied perpendicular to the layer as discussed in Sec.~\ref{sec:model:noneq}.
We address the questions of
how the altermagnetic splitting manifests itself in
transport and to what extent
it persists under the heating caused by the bias.
The two-terminal geometry of
Sec.~\ref{sec:model:noneq} is probably not
the one
most easily realized in experiments,
but it is the minimal setup in which the interplay of altermagnetic
splitting, correlations, and bias voltage can be studied.

We consider bias voltages $V$ between $0$ and $0.3\,t$ and
take the remaining parameters as in Sec.~\ref{sec:am}, i.e.,
 $U = 4{\,t}$, $T = 0.02{\,t}$, and $r = 0.05$ for the altermagnet (AM). For comparison, we also consider the corresponding antiferromagnet (AFM), $r = 0$.

\begin{figure}[t]
  \centering
  \includegraphics[width=\linewidth]{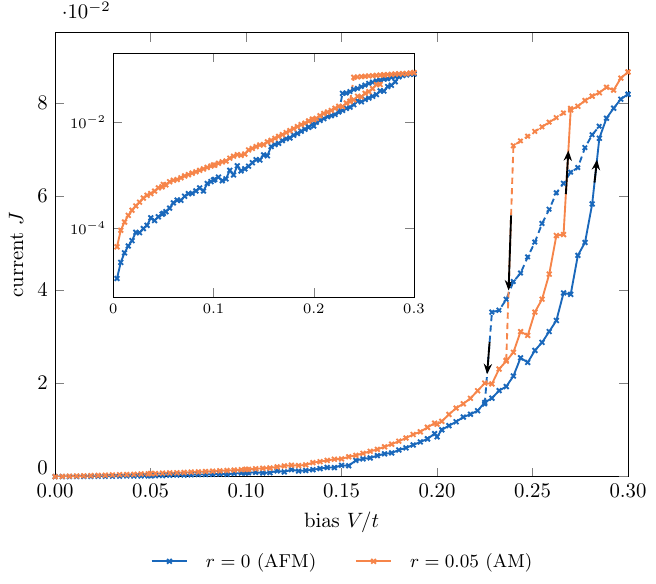}
  \caption{\label{fig:iv}Current $J$ [Eq.~\eqref{eq:MWred}]
  perpendicular to the correlated plane, in units of $et/\hbar$, as a
  function of the bias voltage $V$ for the antiferromagnet (AFM, $r = 0$) and
  the altermagnet (AM, $r = 0.05$), for $U = 4\,t$, $\delta = 0.2$,
  $T = 0.02\,t$, and $v = 0.5\,t$.
  Also shown, near the breakdown: the PBP up/down branches of
  Fig.~\ref{fig:hysteresis} -- up in the same line style as the rest of the curve,
  down as a dashed line.
  Inset: same data on a logarithmic scale.}

\end{figure}

Figure~\ref{fig:iv} shows the resulting current~\footnote{
The isolated spikes in the current originate from occasional instabilities of the DMFT self-consistency loop, related to the fit of the AMEA hybridization function.
}.
  Three regimes can be
distinguished: a low-bias regime in which current transport is
 activated
across the gap; a breakdown regime for $0.20\,t \lesssim V \lesssim 0.28\,t$, in which
the magnetic order starts to be suppressed and the current rises steeply; and a high-bias regime above the breakdown, in which the conductance decreases and the magnetic order is destroyed.

Throughout the low-bias regime, $V \le 0.20\,t$, the current of the AM exceeds that of the AFM,
by a factor of about $2.1$ on average and by up to a factor of almost $4$.
The reason can be seen in Eq.~\eqref{eq:splitting}: the sublattice-staggered NNN
hopping spin-splits the bands and transfers spectral weight into the gap, so
that the effective transport gap is smaller for the AM, even though the staggered
magnetization itself is essentially unchanged between the two cases.
The two curves start merging around $V \approx 0.25\,t$, right at
the breakdown described below.

For $V \lesssim 0.15\,t$ the current is
exponentially small. On a logarithmic
scale it is a smooth, activated curve, as expected for transport across the
antiferromagnetic gap.  A linear fit of $\ln J$ against $V$ over
$0.02\,t \le V \le 0.15\,t$ gives $\mathrm{d}\ln J/\mathrm{d}V \approx
25.5/t$ for the AFM against $19.2/t$ for the AM: the low-bias curve of the AM
is less steep, i.e., its effective transport gap is smaller,
consistent with the spectral-weight argument above.

\begin{figure}[t]
  \centering
  \includegraphics[width=\linewidth]{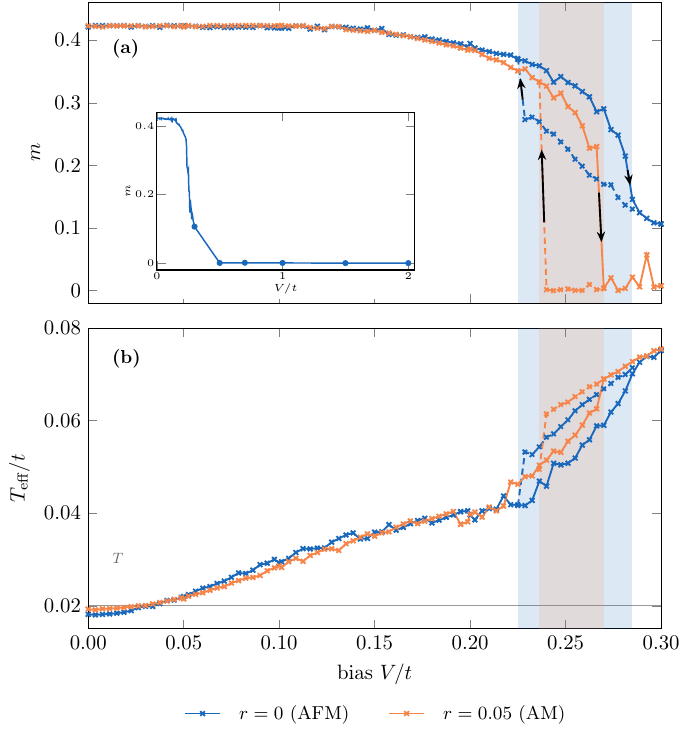}
  \caption{\label{fig:mV}
Breakdown of the magnetic order under bias for the antiferromagnet (AFM) and
  the altermagnet (AM).
  \textbf{(a)} Staggered magnetization $m$ and \textbf{(b)} effective
  temperature $\Teff$ [Eq.~\eqref{eq:Teff}], obtained from the self-energy of
  sublattice $A$ and spin up, as functions of the bias voltage $V$.  The
  horizontal line in (b) marks the reservoir temperature $T = 0.02\,t$.
  Also shown, near the breakdown: the PBP hysteresis of
  Fig.~\ref{fig:hysteresis} -- up in the same line style as the rest of the curve,
  down as a dashed line.
  Shaded areas: hysteresis windows of Fig.~\ref{fig:hysteresis}:
  $0.23625 \le V/t \le 0.270$ for the AM (brown), and $0.225 \le V/t \le
  0.285$ for the AFM (light blue).
  Inset in (a): $m$ of the AFM over a wider bias range, up to
  $V = 2\,t$. The magnetic order of the AFM disappears between $V=0.30\,t$ and
  $0.50\,t$.
 Remaining parameters are as in Fig.~\ref{fig:iv}.}
\end{figure}

\begin{figure}[t]
  \centering
  \includegraphics[width=\linewidth]{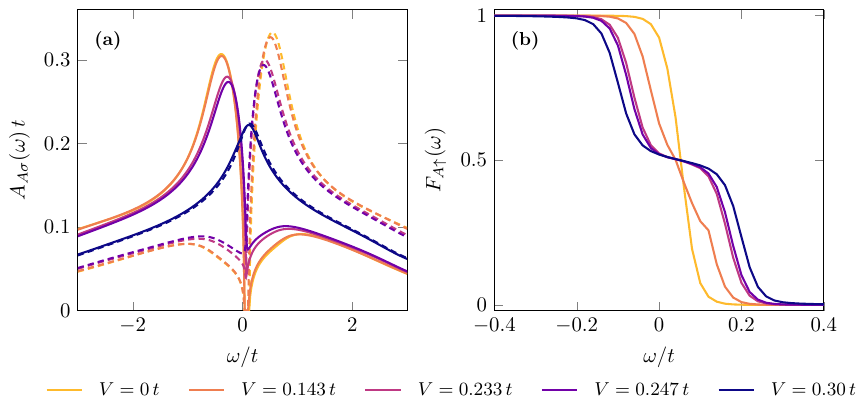}
  \caption{\label{fig:specV}Local spectral function and distribution function
  of the altermagnet on sublattice $A$ across the breakdown, for
  the bias voltages given in the legend.
  \textbf{(a)} Spin-resolved spectral function $A_{A\sigma}(\omega)$ (solid
  lines: $\sigma = \uparrow$; dashed lines: $\sigma = \downarrow$). Both the
  gap and the spin splitting close as $V$ crosses the breakdown.
  \textbf{(b)} Distribution function $F_{A\uparrow}(\omega)$ of the local
  Green's function, defined as in Eq.~\eqref{eq:Fdef} with $\Sigma$ replaced
  by $G_{\mathrm{loc},A\uparrow}$.  For $V > 0$ it shows the two-step
  structure of the reservoir distribution function, Eq.~\eqref{eq:Fgamma},
  which is increasingly smeared out with increasing $V$.  Remaining parameters are as in Fig.~\ref{fig:iv}.}
\end{figure}

Between $V \approx 0.20\,t$ and $V \approx 0.28\,t$ the current rises steeply while
the staggered magnetization collapses [Fig.~\ref{fig:mV}(a)], essentially
in the same way for the two systems.  At the same time, the effective temperature
of Eq.~\eqref{eq:Teff} [Fig.~\ref{fig:mV}(b)] rises well
above the temperature of the reservoirs.
The breakdown is directly visible in the local spectral
function of the AM [Fig.~\ref{fig:specV}(a)]: the gap and
the spin splitting both close as $V$ crosses the
breakdown. The distribution function [Fig.~\ref{fig:specV}(b)] evolves from
the sharp equilibrium Fermi step to a two-step structure, with steps at the two reservoir
chemical potentials $\mu \pm V/2$, which is already substantially smeared out at
$V = 0.30\,t$.  The transition is therefore of the dielectric-breakdown type
familiar from driven Mott insulators
\cite{ec.ok.10,ar.we.13,li.ar.15,ha.ar.23,di.ha.23}: the bias-induced heating
destroys the order that produced the gap. Above the jump, the current-voltage curves of the two systems
approach each other. With $m = 0$ the spin splitting $\Delta_{s}(\kk)$ of
Eq.~\eqref{eq:splitting} vanishes, since it is proportional
to $m$, and the only difference left between the two systems is the NNN hopping $t' = rt = 0.05\,t$. This amounts to a $5\,\%$ correction to the
NN-dominated dispersion, via $h_{+}(\kk)$ of Eq.~\eqref{eq:hpm}.

\begin{figure}[t]
  \centering
  \includegraphics[width=\linewidth]{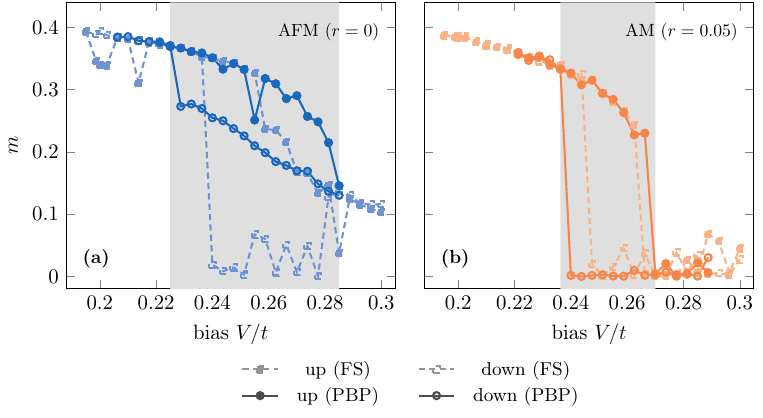}
  \caption{\label{fig:hysteresis}Hysteresis of the staggered magnetization
  $m$ across the magnetic nonequilibrium transition for \textbf{(a)} the AFM ($r = 0$)
  and \textbf{(b)} the AM ($r = 0.05$), obtained with the FS and PBP procedures
  described in the text.
 Shaded areas: the bias range over which the up and down
  branches are resolved as distinct solutions, from where they diverge to
  where they merge back together: $0.23625 \le V/t \le 0.270$ for the AM,
  about $125\,\%$ wider than its FS-defined window, and $0.225 \le V/t \le
  0.285$ for the AFM, about $60\,\%$ wider than its own FS window.
  Remaining parameters are as in Fig.~\ref{fig:iv}.}
\end{figure}

In a bias window around the transition, the DMFT solution becomes bistable:
depending on the hybridization function with which the iteration is started,
it converges either to the magnetic or to the nonmagnetic solution, i.e., the
two solutions have different basins of attraction.
We have tested this with two procedures.
In the point-by-point (PBP) procedure, we go through the bias values one by
one, once with increasing and once with decreasing $V$, and start the
iteration at each $V$ from the converged solution at the previous bias.
This procedure is close to an experiment in which the bias is varied slowly,
so that the system follows the solution it is in until that solution becomes
unstable.
In the fixed-start (FS) procedure, we start the iteration at each $V$ either
from the converged magnetic solution at $V=0.15\,t$ or from the converged
nonmagnetic solution at $V=0.50\,t$.
Because the PBP procedure follows the protocol of a slowly varied
bias, while the FS procedure instead tests, independently at every $V$,
whether a fixed and distant solution remains stable there, we take the PBP
results to be the more trustworthy indicator of which solution is actually
realized, for both the AFM and the AM; the hysteresis windows below and in
Figs.~\ref{fig:hysteresis} and \ref{fig:mV} are therefore defined from
the PBP data rather than from the FS data.
Figure~\ref{fig:hysteresis} shows the FS and PBP results for
both the AFM [panel (a)] and the AM [panel (b)].
For both systems, there is a bias window in which the two PBP sweeps
converge to different solutions.
For the AM, the PBP procedure reproduces the FS results
 up to small fluctuations, but gives a hysteresis window that is about
$125\,\%$ wider.
The coexistence of two solutions suggests a first-order transition.

For the AFM, the picture is more complex, and the up- and
down-PBP sweeps do not merge directly with the FS data, settling onto a
different branch instead. The PBP window is about $60\,\%$ wider than the FS-defined one. The PBP procedure with increasing $V$ stays on the magnetic branch through the whole window, with $m$ decreasing from
$0.37$ to $0.15$. The PBP procedure with decreasing $V$ follows a third solution
with $0.13 \lesssim m \lesssim 0.28$ [Fig.~\ref{fig:hysteresis}(a)].
Continued further down in $V$, this same
down-sweep rejoins the magnetic branch below $V \approx 0.225\,t$, consistent with there being only one stable solution
outside the bistable window.
This behavior points to a richer multistable
landscape, with close basins of attraction,
than the two-branch picture of the AM.

\begin{figure}[t]
  \centering
  \includegraphics[width=\linewidth]{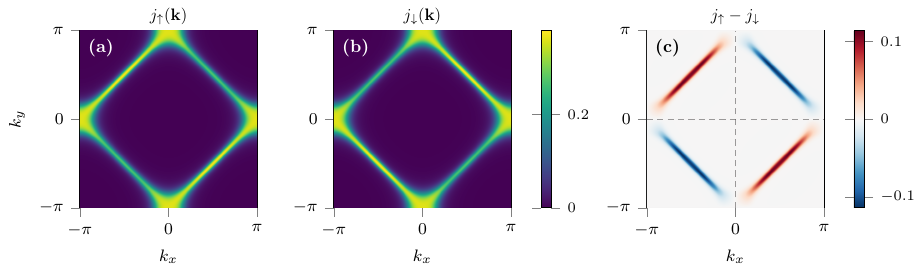}
  \caption{\label{fig:jk} Momentum-resolved current density $j_{\sigma}(\kk)$ of
  the AM at $V = 0.2325\,t$, shortly below the
  breakdown, for \textbf{(a)} spin up and \textbf{(b)} spin down (common
  color scale), and \textbf{(c)} their difference $j_{\uparrow}(\kk) -
  j_{\downarrow}(\kk)$.  Here, $j_{\sigma}(\kk)$ is obtained from
  Eq.~\eqref{eq:MWred} by replacing the local spectral function with its
  $\kk$-resolved counterpart.
  Remaining parameters are as in Fig.~\ref{fig:iv}.}
\end{figure}

The momentum-resolved current density provides a sharper diagnostic of the
splitting.  Since $J_{A\uparrow} = J_{B\downarrow}$, the current averaged
over the two sublattices is the same for the two spin directions.
This does not hold for its distribution in momentum space.  Replacing the local spectral
function $A_{\lambda\sigma}(\omega)$ in Eq.~\eqref{eq:MWred} by its
$\kk$-resolved counterpart $-\mathrm{Im}\,[\mat{G}^{R}_{\sigma}(\kk,\omega)]_{\lambda\lambda}/\pi$
defines a current density $j_{\sigma}(\kk)$ for each spin direction. Figure~\ref{fig:jk} shows the
result for the AM at $V=0.2325{\,t}$, shortly below the breakdown.  Both $j_{\uparrow}(\kk)$ [panel (a)] and
$j_{\downarrow}(\kk)$ [panel (b)] are concentrated on the magnetic zone boundary
$|k_{x}|+|k_{y}|=\pi$, which is brighter in the second and fourth quadrants for $j_{\uparrow}$
and in the first and third for $j_{\downarrow}$.  The difference between the two spin directions [Fig.~\ref{fig:jk}(c)] shows this more clearly: it displays the same four-lobe $d_{xy}$ pattern as
Eq.~\eqref{eq:splitting}, now for a \emph{current} instead of a
spectral weight.
While the total spin current vanishes, its momentum
distribution is a direct nonequilibrium fingerprint of
altermagnetism and the transport counterpart of the spin-splitter
effect \cite{go.sm.21,ba.zh.23}.

\begin{figure}[t]
  \centering
  \includegraphics[width=\linewidth]{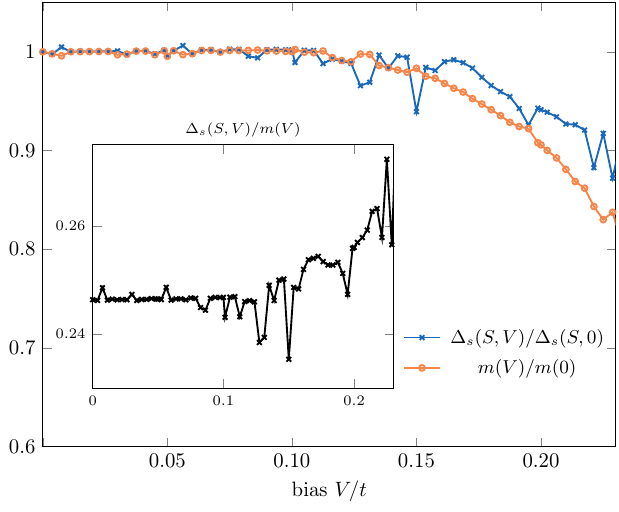}
  \caption{\label{fig:splitting} Bias dependence of the spin splitting
  of the altermagnet ($r = 0.05$).  Main panel: splitting of the lower band
  at $S = (-\pi/2,\pi/2)$, $\Delta_{s}(S,V)$, defined as in
  Fig.~\ref{fig:bzsplit}(a), and staggered magnetization $m(V)$, each
  normalized to its value at $V = 0$.  Inset: ratio $\Delta_{s}(S,V)/m(V)$
  in units of $t$.
Remaining parameters are as in Fig.~\ref{fig:iv}.}
\end{figure}

The altermagnetic splitting is more robust against the bias-induced heating than
the order parameter from which it derives. This can be seen in
Fig.~\ref{fig:splitting}, which shows, for the AM and for $V$ between $0$ and $0.23\,t$, the splitting of Eq.~\eqref{deltas} at $S=(-\pi/2,\pi/2)$, where it is largest, as a function of the bias, $\Delta_{s}(S,V)$,
together with $|m(V)|$ of Fig.~\ref{fig:mV}(a), each normalized to its value at $V=0$.
The splitting decreases more slowly than the order parameter, so that
the ratio $\Delta_{s}(S,V)/m(V)$, shown in the inset,
increases with $V$.
Therefore, correlations do not simply renormalize the splitting by a
fixed factor, as the comparison with the Hartree bands in equilibrium
(Sec.~\ref{sec:am}) already suggested.
Owing to this slower decrease of $\Delta_{s}$, the altermagnetic signature is reduced less than the order parameter when the transition is approached.

\begin{figure}[t]
  \centering
  \includegraphics[width=\linewidth]{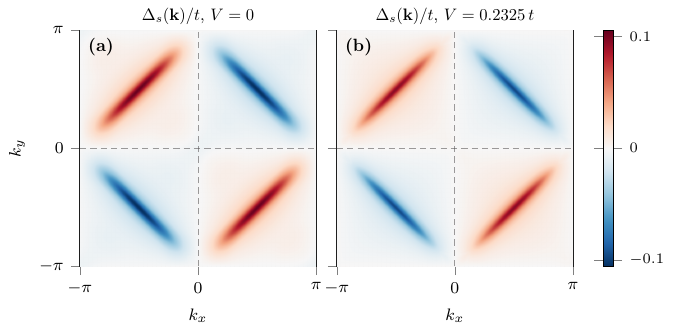}
  \caption{\label{fig:bzsplit_driven} Spin splitting of the lower band,
  $\Delta_{s}(\kk)$, defined as in Fig.~\ref{fig:bzsplit}(a), in the
  Brillouin zone of the altermagnet \textbf{(a)} in equilibrium
  [same data as in Fig.~\ref{fig:bzsplit}(a)] and \textbf{(b)} at
  $V = 0.2325\,t$, the same bias as in Fig.~\ref{fig:jk}, shortly
  below the bistable region (common color
  scale).    In (b) the
  maximum of $|\Delta_{s}|$ is reduced by about $9\,\%$ with respect to
  (a).  Remaining parameters are as in Fig.~\ref{fig:iv}.}
\end{figure}

Figure~\ref{fig:splitting} shows the behavior of the splitting at the single
point $S$. To show that this point is representative,
Fig.~\ref{fig:bzsplit_driven} compares the splitting $\Delta_{s}(\kk)$ of the
AM in the whole BZ in equilibrium [panel (a), same data as in Fig.~\ref{fig:bzsplit}(a)]
with the one at $V=0.2325{\,t}$ [panel (b)], shortly below the breakdown.  The
four-lobe pattern is unchanged in shape, and its maximum is reduced by only
about $9\,\%$.  The comparatively weak reduction of the splitting under bias
is thus not a peculiarity of the point $S$ but holds in the whole BZ.

\FloatBarrier

\section{Conclusions}\label{sec:concl}

We have studied a minimal model of a correlated altermagnet, a
2D Hubbard model with a sublattice-dependent NNN
hopping, in equilibrium and under a bias voltage applied perpendicular to
the plane. Correlations were treated within steady-state nonequilibrium DMFT, using FEC-AMEA
\cite{fu.ar.26u} as impurity solver.

In equilibrium, the $d$-wave spin splitting is not suppressed by the electronic correlations
but enhanced: {while interactions shift the quasiparticle
bands toward the Fermi level with respect to the static mean-field dispersion}, the
splitting is approximately a third larger than the static mean-field value at the
same order parameter.  Under a perpendicular bias,
the altermagnet carries substantially more current than the
corresponding antiferromagnet in the low-bias regime, on average by a factor of $2.1$
and by up to a factor of almost $4$. At $V \approx 0.25\,t$ the
bias-induced heating destroys the magnetic order in a transition of the
dielectric-breakdown type that appears to be first order: starting the DMFT loop from the magnetic and
from the nonmagnetic solution yields a hysteresis loop, which is narrower for the altermagnet than for the
antiferromagnet.  Above the breakdown, the currents of the two systems
approach each other.  Up to the breakdown, the
splitting decreases more slowly with increasing bias than the order parameter from which it derives.  Finally, the momentum-resolved
current carries the $d$-wave pattern even though the net spin current vanishes
in this geometry.

Several extensions could be addressed in the future.  An in-plane electric field can select a single lobe
of the $d$-wave pattern and produce a net spin current \cite{fu.ar.26u.fd}.
Further directions are $g$-wave lattices, multiorbital models~\cite{ma.we.25}, and
phonons as an additional dissipation channel \cite{ma.ga.22,ma.we.23}.

\begin{acknowledgments}
This research was funded by
 NaWi Graz.  Results have been obtained using the A-Cluster and S-Cluster at TU Graz as well as the Austrian Scientific Computing (ASC) infrastructure.
\end{acknowledgments}

\section*{Data and Code Availability}
The data supporting the findings of this study, including the dataset used to generate the figures, are openly available in the TU Graz Repository at \href{https://repository.tugraz.at/uploads/2fezn-6m909}{\texttt{doi:10.3217/2fezn-6m909}}. The code implementing the nonequilibrium iterated perturbation theory impurity solver used in this manuscript can be found at \href{https://github.com/mazzocch/neq-kk-ipt-solver}{\texttt{neq-kk-ipt-solver}}.

\section*{AI Use Disclosure}
The authors used Claude (Anthropic; models Claude Sonnet 5, Sonnet 5.5, Opus 5, and Opus 5.5, via Claude Code) to assist with revising the manuscript text, writing and debugging data-analysis and plotting scripts, generating figures from the authors' simulation data, and checking equations and numerical values against the data and code. The authors directed this work, reviewed and verified all AI-assisted text, code, equations, and figures, and take full responsibility for the content.

\appendix

\section{Hartree-Fock results}\label{sec:am:valid}

To validate our implementation of the model,
Eqs.~\eqref{eq:H}--\eqref{eq:hAB},
 we compare with
 the Hartree-Fock phase diagram of
Ref.~\cite{da.le.24}. To this end, we run the DMFT loop with the Hartree
self-energy $\Sigma^{R}_{\lambda\sigma} = U n_{\lambda\bar\sigma}$ for $U$ between
$t$ and $4\,t$,
$r = 0.3$, $\delta = 0.2$, and $T = 0.001\,t$, and for two values of the coupling to the reservoirs,
$v=0.05\,t$ and $v=0.5\,t$.

\begin{figure}[t]
  \centering
  \includegraphics[width=\linewidth]{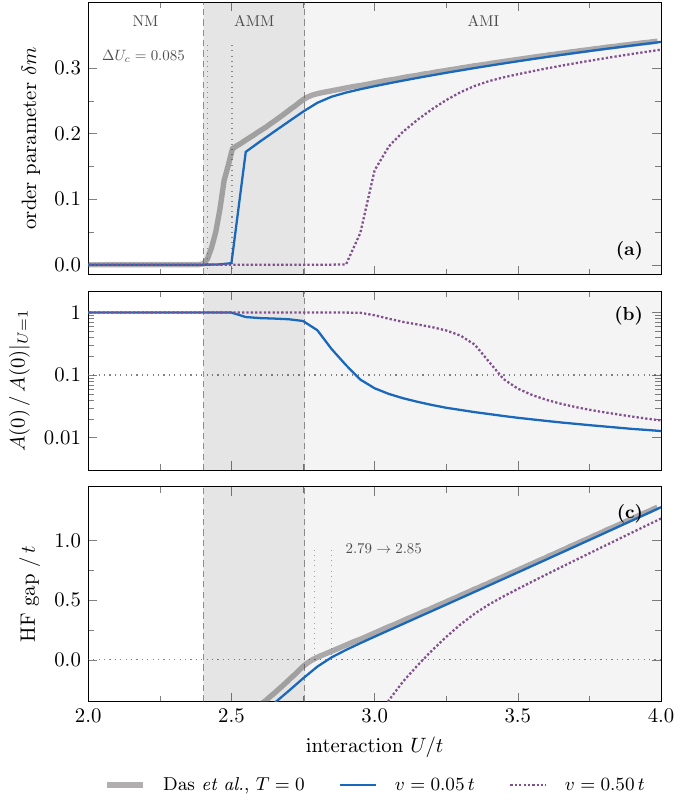}
  \caption{\label{fig:orderparam}Hartree-Fock benchmark against
  Ref.~\cite{da.le.24} as a function of $U$, for $r = 0.3$, $\delta = 0.2$,
  $T = 0.001\,t$, and filling $n = 1$.  Thick gray lines: $T = 0$ results
  extracted from Fig.~2(c) of Ref.~\cite{da.le.24}.  Solid blue and dotted
  purple lines: present work for the reservoir couplings $v = 0.05\,t$ and
  $v = 0.5\,t$, respectively.  The background shading and the vertical dashed
  lines indicate the normal-metal (NM), altermagnetic-metal (AMM), and
  altermagnetic-insulator (AMI) phases of Ref.~\cite{da.le.24}, with the
  boundaries read off their figure.
  \textbf{(a)} Order parameter $\delta m = (n_{A\uparrow}-n_{A\downarrow})/2
  = m/2$, in the convention of Ref.~\cite{da.le.24}.  The vertical dotted
  lines mark the onset of magnetic order in Ref.~\cite{da.le.24} and in our
  $v = 0.05\,t$ data, which differ by $\Delta U_{c1} = 0.085\,t$.
  \textbf{(b)} Spectral function at the chemical potential, $A(\omega = 0)$,
  normalized to its value at $U = t$.
  \textbf{(c)} Indirect gap of the Hartree bands, Eq.~\eqref{eq:bands},
  evaluated with the respective $\delta m$ of (a); negative values correspond
  to overlapping bands.  The vertical dotted lines mark the opening of the
  gap at $U = 2.79\,t$ [Ref.~\cite{da.le.24}] and $U = 2.85\,t$ (present
  work, $v = 0.05\,t$).}
\end{figure}

For $r \neq 0$ particle-hole symmetry is broken, so that
$\varepsilon_{f} = -U/2$ no longer corresponds to half filling. Since
Ref.~\cite{da.le.24} works at $n=1$, we adjust $\varepsilon_{f}$ in each
iteration of the self-consistency loop such that the filling stays at $n=1$.
 As $U$ increases at fixed $r = 0.3$, the system passes through the
three phases indicated in Fig.~\ref{fig:orderparam}: a normal metal at small
$U$, where the order parameter [panel (a)] vanishes and the spectral weight
at the chemical potential [panel (b)] keeps its noninteracting value; an
altermagnetic metal once $U$ exceeds the onset of magnetic order at
$U_{c1}=2.50\,t$ (for $v = 0.05\,t$), where the order parameter grows
continuously while the system remains metallic; and an altermagnetic
insulator once $U$ exceeds the gap-opening value $U_{c2}=2.85\,t$, where the
spectral weight collapses to zero as the Hartree gap [panel (c)] opens.
There are thus two distinct transitions, with the altermagnetic metal
between them.
For the weak coupling $v = 0.05\,t$, all three quantities closely follow the results of
Ref.~\cite{da.le.24} in the whole range of $U$.
The onset of magnetic order is shifted by only $\Delta U_{c1} = 0.085\,t$ with respect to Ref.~\cite{da.le.24}, as marked in Fig.~\ref{fig:orderparam}(a).
 This residual shift is consistent with, but not fully accounted for by, the small broadening produced by the reservoir at this coupling; the remainder is likely a residual difference in grid and convention between the two calculations.
For the stronger coupling, $v = 0.5\,t$, which is the value used in the DMFT
calculations of Sec.~\ref{sec:results}, the onset $U_{c1}$ is shifted by
a much larger amount, $0.41\,t$, with respect to the weak-coupling
result.

\bibliography{references_database,my_refs}

\begin{thebibliography}{73}
\bibitem [{not()}]{note.gauge}%
  \BibitemOpen
  \href@noop {} {}\bibinfo {note} {In the gauge used here the Bloch phases are
  attached to the actual sublattice positions, so that $\gamma(\vec k)$ retains
  the form factor of the underlying square lattice while $h_{A/B}(\vec k)$ are
  invariant under $\vec k \to \vec k + \vec Q$ with $\vec Q = (\pi,\pi)$.
  Integrals over the magnetic Brillouin zone may then equivalently be carried
  out over the full square-lattice zone with a factor $1/2$.}\BibitemShut
  {Stop}%
\end{thebibliography}

\end{document}